\documentclass[prl,
reprint,
twocolumn,
aps,
superscriptaddress,
article]{revtex4-2}
\usepackage{epsfig}
\usepackage{graphicx}%
\usepackage{dcolumn}%
\usepackage[caption=false]{subfig}
\usepackage{hyperref}
\usepackage{ulem}
\usepackage{bm}%
\usepackage{color}
\usepackage{braket}
\usepackage{latexsym}
\usepackage{todonotes}
\usepackage{amsmath}
\usepackage{amssymb}
\hypersetup{bookmarks,
            colorlinks,
           citecolor=red,
            filecolor=blue,
           urlcolor=blue,
           pdfpagemode=None}
\usepackage{latexsym}
\usepackage{physics}
\usepackage{lipsum}
\usepackage{lineno}
\usepackage{multirow}
\def \beq{\begin{eqnarray}}
\def \eeq{\end{eqnarray}}

\newcounter{para}

\makeatletter
\newcommand{\subfiglabel}[2]{%
  \protected@edef\@currentlabel{\thefigure(#2)}\label{#1}}
\makeatother

\begin{document}
\title{Semiclassical thermal phase diagram of interacting Wigner molecules}

\author{Patrick Xue}
\thanks{P. X. and R. V. contributed equally to this work.}
\affiliation{Department of Physics, Carnegie Mellon University, Pittsburgh, PA 15213, USA}
\author{Rokas Veitas}
\thanks{P. X. and R. V. contributed equally to this work.}
\affiliation{Department of Physics, Carnegie Mellon University, Pittsburgh, PA 15213, USA}
\author{Francisco Machado}
\affiliation{ QuTech, Delft University of Technology, PO Box 5046, 2600 GA Delft, The Netherlands}
\author{Ahmed Khalifa}
\affiliation{Department of Physics, Carnegie Mellon University, Pittsburgh, PA 15213, USA}
\author{Shubhayu Chatterjee}
\affiliation{Department of Physics, Carnegie Mellon University, Pittsburgh, PA 15213, USA}

\begin{abstract}
The interplay of spin and orbital degrees of freedom in Mott insulators is key to the emergence of many different forms of unconventional magnetic order. 
Motivated by recent experimental observations in moir\'e semiconductors, we study the thermal phase diagram of the insulating state at a filling of three electrons per site with classical Monte Carlo techniques.
Each site hosts an electronic Wigner molecule where the local state space is fourfold degenerate---a combination spin $S = 1/2$ and orbital chirality $\eta = \pm 1$---and interacts via effective spin-orbital Hamiltonian on the triangular lattice. 
Treating these degrees of freedom as classical vectors, we find agreement with the classical zero-temperature diagram at low $T$, even in the presence of dimers, which we account for using a novel Metropolis-Hastings update scheme that allows us to capture the competition between spin-ordering and valence bond solids. 
We clarify the nature of the phase transitions at finite temperature, and we find that the scalar orbital chirality, previously observed as induced by quantum fluctuations at zero temperature, can also be induced by thermal fluctuations in the finite-temperature classical setting.
\end{abstract}

\maketitle

The Fermi-Hubbard model is one of the simplest models of interacting electrons on a lattice~\cite{Arovas_2022,ColemanBook,Auerbach_Book}, but its finite-temperature phase diagram remains elusive in two or higher dimensions.
One tractable limit of this paradigmatic model corresponds to the strong coupling Mott insulator, where the on-site repulsion $U$ between electrons is much larger than their kinetic energy characterized by nearest-neighbor hopping $t$. 
In this limit, the charge fluctuations are quenched at the filling of one electron per site in a single-orbital model, leaving a spin-half degree of freedom to fluctuate at each site. 
The low-energy physics of the single-orbital Mott insulator is thus described by an effective Hamiltonian that couples interacting spins at nearby sites, dominated by a nearest-neighbor Heisenberg exchange $J \sim 4 t^2/U$ in spin-rotation symmetric systems~\cite{Auerbach_Book}. 
However, when multiple localized orbitals are present, both orbital and spin degrees of freedom can fluctuate even though the charge fluctuations remain quenched.
The resulting spin-orbital interactions generated new phases that couple these degrees of freedom in unconventional ways.

Lying at the intersection of solid state materials and cold-atom quantum simulators, moir\'e heterostructures~\cite{andrei2021marvels,mak2022semiconductor,aggarwal2022primer} offer a new route to simulate the two-dimensional Fermi-Hubbard model~\cite{kennes2021moire,mak2026simulating}.
In this set-up, the localized electronic orbitals are formed by the minima of the moir\'e potential, and the electrons can hop between the minima at different moir\'e unit cells.
First proposed in the context of moir\'e transition metal dichalcogenides (TMDs)~\cite{wu2018hubbard,tang2020simulation,xu2022tunable}, the variety of experimental tuning knobs, e.g., materials, stacking geometry, applied fields, etc, opens up a route to engineer the ratio of kinetic to interaction energy of the electrons by controlling the confining potential/moir\'e length. 
This results in a wealth of effective spin-Hamiltonians characterized by frustration and novel phenomena~\cite{pan2020band,kiese2022tmds,motruk2023kagome}. 

Typically, however, the moir\'e confining potential hosts multiple localized orbitals. 
Therefore, the inter-orbital electronic repulsion also becomes important at higher integer fillings $\nu \geq 2$. 
In particular, at the filling of three carriers per moir\'e unit cell ($\nu = 3$), the Coulomb interaction splits the charge density within one site into a localized trimer, a ``Wigner molecule'', as proposed theoretically~\cite{Reddy2023,Luo2023,Yannouleas} and subsequently observed experimentally in twisted WS$_2$~\cite{CrommieWang2024} and twisted MoTe$_2$~\cite{Liu_2026}.
If the Coulomb repulsion is not very strong, this localized Wigner molecule has total spin $S=1/2$ in addition to a twofold-degenerate orbital angular momentum $L^z = \pm 1$, yielding a four-dimensional local Hilbert space~\cite{Reddy2023,KVMC2026}. 
The resultant interacting Hamiltonian that couples these local spin/orbital degrees of freedom in the insulating state was derived in Ref.~\cite{KVMC2026}, which used tensor-network methods to study its zero temperature phase diagram.
However, key to the experimental observability of spin-orbital coupled phases is their stability to finite temperature. 
The presence of both geometric and exchange frustration, and the competition between classical spin-orbital ordering and spin-entangled phases like valence bond crystals makes it challenging for existing numerical methods to understand the effect of thermal fluctuations on the phase diagram.

In this paper, we develop and use semi-classical numerical techniques to study the finite temperature phase diagram for spin-orbital magnetism in a Wigner molecular lattice.  
We begin by introducing the spin-orbital model on a triangular lattice that describes the Mott insulating state of Wigner molecules in twisted WS$_2$ at $\nu = 3$, and discuss its symmetries. 
We then study the thermal phase diagram where the spin degrees of freedom are pinned by a strong in-plane magnetic field, and only the orbital degrees of freedom are allowed to fluctuate. 
Remarkably, even though the low temperature ordered phases are all collinear, we find that thermal fluctuations lead to the emergence of strong scalar chirality fluctuations near the phase boundaries. 
Next, we consider the full spin-orbital Hamiltonian without an applied field.
We discuss the emergence of both ferromagnetic and multiferroic phases, as well as the nature of the associated thermal transitions to the high temperature disordered phase. 
Finally, to account for possible quantum phases that preserve spin-rotation symmetry but break translation symmetry via formation of a pattern of bond singlets (valence bond solid or VBS phases)~\cite{ReadSachdev89,ReadSachdev90,SachdevBhatt90}, we expand our state space to include spin-dimers between neighboring sites that approximates entangled spin-singlets.
We develop a novel set of Monte Carlo updates that enable the study of coupled spin-monomer spin-dimer model where the spins are also coupled to the orbital degrees of freedom (always treated as monomers because of their reduced symmetry) while satisfying detailed balance. 
Using our technique, we study how representative points in the classical phase diagram is affected by the presence of dimers, finding regimes where a VBS phase is stabilized at low temperatures.

\begin{figure}
    \centering
    \includegraphics{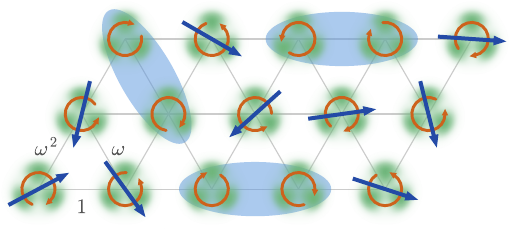}
    \caption{Schematic of our model of spin-orbital magnetism in a triangular lattice of three-electron Wigner molecules, with the trimerized electronic charge density at each site shown in green. The trimer spins $\bm S$ (in blue) are time-reversal odd and pseudovectors under the point group and spin rotation. Our semiclassicalization scheme extends the configuration space to include nearest-neighbor spin-singlet dimers. We represent the orbital pseudospins $\bm \eta$ (in orange) as classical unit vectors; $\eta^z$ is orbital angular momentum, while $\bm{\eta}^\parallel$ is a coherence between different orbital states which induces an electrical polarization. The bond-dependent phases $\nu_{ij}$ are assigned as on the bottom-left plaquette, where $\omega = e^{2\pi i / 3}$ is a cubic root of unity. This phase pattern is can be propagated to other bonds with the translational symmetry of the lattice.}
    \label{fig:-schematic}
\end{figure}

\begin{figure*}
    \centering
    \includegraphics{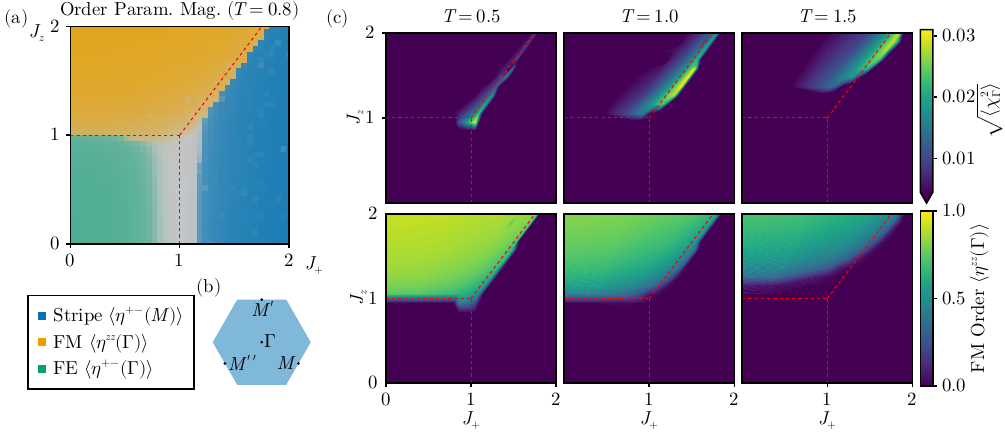}
    \caption{(a) Thermal classical phase diagram at $T=0.8$. Order parameters are shown with color brightness proportional to their magnitude for $L=72$. Ground state phase boundaries are indicated by dotted red lines, and lack of any order is shown in gray. Order first disappears below $T=0.8$ along the FE/stripe boundary and expands outwards at greater temperatures. (b) Schematic of the Brillouin zone with relevant high symmetry points labeled. (c) Scalar chirality $\chi$ and magnetization order across the FM-FE-Stripe boundaries, extrapolated to infinite system size. At the transition between the FM and paramagnet (PM) for $J_+/T\gtrsim 1$, $\ev{\chi_\Gamma^2}$ peaks, indicating chiral fluctuations.}
    \label{fig:full-interchi}
\end{figure*}

\section{Hamiltonian and symmetries}
We begin with a review of the effective spin-orbital Hamiltonian and its symmetries at filling $\nu = 3$, following Ref.~\cite{KVMC2026}.
In $\Gamma$-valley twisted TMDs, the moir\'e potential confines electrons at triangular lattice moir\'e sites. 
At $\nu = 3$ electrons per moir\'e site, on-site Coulomb repulsion pushes the electronic charge density apart to the corners of an equilateral triangle, aided by weak pinning effects from the $C_{3z}$-symmetric moir\'e potential. 
Thus, each site is locally described by a trimerized charge density, dubbed a Wigner molecule [Fig.~\ref{fig:-schematic}]~\cite{Reddy2023,Luo2023,Yannouleas,CrommieWang2024,Liu_2026,KVMC2026,Yannouleas_2026}. 

The low-energy quantum state space of each Wigner molecule is described by the tensor product of a spin-half degree of freedom $\bm{S}$ and a two-level orbital pseudospin $\bm{\eta}$ corresponding to chirality $L^z = \pm 1$~\cite{KVMC2026}. 
The spin $\bm{S}$ of each trimer transforms in the spin-1/2 representation of an $\mathrm{SO}(3)$ rotation symmetry, and the orbital pseudospin $\bm{\eta}$ transforms under the space group $C_{3v}$ of the lattice as a pseudovector.  
Additionally, in-plane $\bm{\eta^\parallel}$ is even under time-reversal $\cal{T}$, indicating that $\bm{P} \sim \hat{z} \times \bm{\eta}$ captures the effective electrical polarization of each Wigner molecule. 
By contrast, $\bm S$ and $\eta^z$ are odd under $\cal{T}$, and their ordering indicates magnetization of the molecule.

\begin{table}[t!]
\begin{center}
\begin{tabular}{ |c|| c|c| c|} 
 \hline
 \multirow{2}{*}{Symmetry}&  \multirow{2}{*}{Spin ($\bm{S}_i$) } & \multicolumn{2}{c|}{Pseudospin}\\
 &  & (${\eta}^+_i$) &  ($\eta^z_i$)
\\
\hline \hline 
 \rule{0pt}{3ex}$\mathcal{C}_{3z}$ & $R\qty(\hat z, \frac{2\pi}{3}) \bm{S}_{\mathcal{C}_{3z} \bm{r}_i}$ & $\omega^2 \eta^+_{\mathcal{C}_{3z} \bm{r}_i}$ & $\eta^z_{\mathcal{C}_{3z} \bm{r}_i}$ \\ 
 \rule{0pt}{4ex}$M_y$ & $R(\hat x, \pi) \bm S_{M_y \bm{r}_i}$ & $ \eta^-_{M_y \bm{r}_i}$ & $- \eta^z_{M_y \bm{r}_i}$  \\ 
 \rule{0pt}{4ex}$\mathcal{T}$ & $-\bm{S}_i$ & $\eta^{-}_i$ &  $- \eta^z_i$ \\
 \rule{0pt}{4ex}SO(3)$_s$ & $ R(\hat{\bm n} , \theta)   \bm{S}_i  U_s$ & $\eta^+_i$ & $\eta^z_i$
 \\
 \hline 
\end{tabular}

\caption{Point-group and internal symmetry actions on the low-energy degrees of freedom $(\bm{S}, \bm{\eta})$ of Wigner molecules at $\nu = 3$. 
The three columns show the result of each symmetry transformation on the variables $\bm{S}_i$, $\eta^+_i$, and $\eta^z_i$, respectively. Here, $R(\hat{\bm{n}},\theta)  \in \mathrm{SO}(3)$ is the rotation matrix about $\hat{\bm{n}}$ by angle $\theta$, $\mathcal{C}_{3z} \bm{r}_i$ is the rotation of the vector $\bm{r}_i$ by $2\pi/3$ about the $z$-axis, $M_y \bm{r_i} = M_y(x_i, y_i) \equiv (-x_i,y_i)$ is a spatial reflection, and $\omega \equiv e^{2\pi i/3}$ is a cube root of unity.}
\label{tab:sym}
\end{center}
\renewcommand{\arraystretch}{1}
\end{table}

The full set of symmetries of the Hamiltonian, relevant to $\Gamma$-valley moir\'e TMDs, is tabulated in Table~\ref{tab:sym}.
The minimal nearest-neighbor Hamiltonian consistent with these symmetries is 
\begin{align}
\label{eq:qham}
    \notag
   \mathcal{H} &= \sum_{\langle ij\rangle} \bigl[\left(J_H + H_{zz}^{s} + H_{+-}^{s} + H_{++}^{s} + H_{+}\right) \bm{S}_{i}\cdot\bm{S}_{j}\\ 
   & \hspace{10mm}+\left(H_{zz}^o + H_{+-}^o + H_{++}^o\right)\bigr],\\[2mm]
   H_{zz}^{\alpha} &= J_{zz}^{\alpha}\eta^z_i\eta^z_j \notag \\ \notag
   H_{+-}^{\alpha} &= J_{+-}^{\alpha}e^{i\theta_{+-}^\alpha}\eta^+_i \eta^-_j + h.c.\\\notag
   H_{++}^{\alpha} &= J_{++}^{\alpha}\left(\gamma_{ij}\eta^+_i \eta^+_j + h.c.\right)\\\notag
   H_{+} &= J_{+}e^{i\theta_{+}}\left(\gamma_{ij}^\ast\eta^+_i +\gamma_{ij}\eta^-_j\right) + h.c.,\notag
\end{align}
where $\eta^\pm = \eta^x \pm i \eta^y$, and $\gamma_{ij} = 1, e^{2\pi i/3}, e^{4\pi i/3}$ is a bond-dependent phase assigned such that $C_{3z}$ symmetry is preserved, and the $J$ and $\theta$ are various  couplings of the model, of which there are 11 in total.  
Given a particular microscopic set-up, these couplings can be derived by perturbation theory, with contributions from the direct Coulomb repulsion as well as exchange and super-exchange interactions. 
For a detailed derivation in the context of twisted bilayer WS$_2$ where a lattice of Wigner molecules was observed in experiments, we refer the reader to Ref.~\onlinecite{KVMC2026}.

\section{Thermal phase diagram}
The full parameter space of the Hamiltonian in Eq.~\ref{eq:qham} has 11 real couplings, which is too complicated to explore comprehensively. 
Therefore, we first consider an ``orbital-only'' model where the spins $\bm{S}$ are fully polarized~\cite{veitaskhalifa2026}. 
This may be achieved by a strong in-plane magnetic field $\bm{H}$ perpendicular to the mirror-plane, that couples linearly to $\bm{S}$ but not to $\bm{\eta}$, therefore polarizing the spins [see Ref.~\onlinecite{veitaskhalifa2026} for further details].
Aside from the reduction of coupling, an additional advantage of the simpler model is that the symmetries of $\bm{\eta}$ are all discrete, allowing for non-zero temperature phase transitions to ordered phases which can be studied via classical Monte Carlo. 
Subsequently, we will consider the full spin-orbital Hamiltonian $\cal{H}$ in Eq.~\eqref{eq:qham}, with couplings $\{ J, \theta\}$ derived for twisted homobilayer WS$_2$ as a function of two experimentally tunable parameters --- the moir\'e superlattice length $a_M$ and the substrate dielectric constant $\varepsilon_r$, and develop a semiclassical technique that can also capture entangled spin-singlets in addition to spin/orbital-ordered phases.

\begin{figure*}
\centering
    \includegraphics{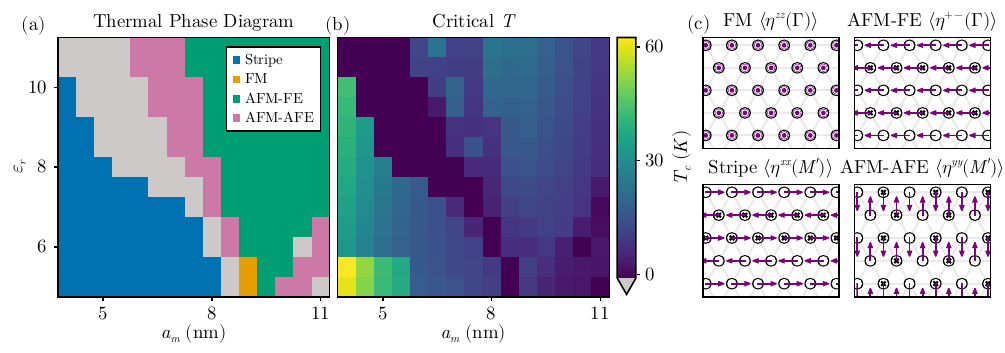}
    \caption{(a) The $\eta$ critical temperature $T_c$ varies across the diagram. The stripe is especially stable, and the states with no clear classical ground state are the least stable. (b) Thermal phase diagram of dominant $\eta$ correlations at each point when extrapolating to infinite system size. (c) Order parameters and schematics of the ordered phases, spins are in/out of plane, represented by black crosses on sites. $\eta$s shown by purple in-plane vectors and out of plane dots for the FM. Note that for stripe and AFM-AFE, add $C_3,C_3^2$ rotated order parameters to be invariant under $C_3$.}
    \label{fig:fulldiagram-order}
\end{figure*}

\subsection{Spin-polarized Hamiltonian}
The spin-polarized Hamiltonian takes a substantially simpler form in terms of the orbital pseudospin $\bm{\eta}$: 
\begin{equation}
\begin{split}
H_{\mathrm{pol}} &= - \sum_{\langle ij \rangle} \bigg[ J_{z} \eta^z_i \eta^z_j + \left(\frac{J}{2} \eta^+_i \eta^-_j +\mbox{h.c.} \right) \bigg] \\
  &\quad - \sum_{\langle ij \rangle}  J_+( \gamma_{ij}  \, \eta^+_i \eta^+_j + \mbox{h.c.} ).
\label{eq:H}
\end{split}
\end{equation}
Motivated by experiments on twisted TMDs, we take $J$ to be ferromagnetic and fix $J = 1$ which sets the overall energy scale.
We perform finite-temperature classical Monte Carlo simulations of this model, using standard Metropolis-Hastings implemented in the \texttt{Carlo.jl} package to perform and analyze these simulations \cite{weber_carlojl_2025}.

The thermal phase diagram of this model is controlled by two parameters $J_+$ and $J_z$, and features three symmetry-broken phases at low temperature. We diagnose their order using the momentum-space correlation function 
\begin{align}
\eta^{\alpha\beta}(\bm k) = \ev{\eta^\alpha_{\bm k} \, \eta^\beta_{-\bm k}} .
\end{align}
At large $J_+$, the interaction prefers a stripe-like antiferroelectric phase with a two-site unit cell and order at $\eta^{+-}(M)$, whereas at large $J_z$ the preferred state is ferromagnetic with uniform out-of-plane ordering in $\eta^{zz}(\Gamma)$. 
When $J$ is the largest energy scale, the $\bm{\eta}$ moments align in-plane, leading to a ferroelectric phase with spontaneous in-plane electrical polarization $\bm{P} \sim \hat{z} \times \langle \bm{\eta} \rangle$. 

A cut of the thermal phase diagram showing these correlation functions at $T = 0.8 J$ is shown in Fig.~\ref{fig:full-interchi}(a). The classical ground state diagram in \cite{veitaskhalifa2026} is broadly reproduced except near the stripe-FE boundary, where the competition is strong. The ordered FM and stripe phases are stable at non-zero temperatures because they have a finite number of discrete ground states. We find that the corresponding thermal transitions are continuous.

The FE ground state, however, has an accidental $\mathrm{U}(1)$ symmetry, as the $J_+$ terms cancel for a uniform configuration. In all the finite $T$ that we probe, we observe that the order extrapolates to zero in the thermodynamic limit. In this regime, this system is effectively modeled by an easy-plane XXZ model with a $\mathbb Z_6$ anisotropy introduced by $J_+$ in the presence of thermal fluctuations.  On RG grounds, we expect that this model has a low-temperature FE-ordered phase, a medium-temperature Berezinskii-Kosterlitz-Thouless (BKT) phase with critical correlations and continuously varying exponents, and a high-temperature paramagnet, all separated by BKT-type transitions \cite{joseZ6XYRG1977, otsukaSixStateClockSpec2006}. BKT transitions are well-known to be difficult to pinpoint in finite-size data because of their very long long correlation lengths; we leave further study of this regime with more specialized methods to future work \cite{tomitaProbabilityChangingClusterAlgorithm2002,matsuoBerezinskiiKosterlitzThoulessTransitionsSixstate2006}. Fig.~\ref{fig:full-interchi}(a) thus shows the measured order parameters at a single size $L=72$, somewhat before the true infrared theory is reached.

Even though the low-temperature phase diagram follows our expectations and features only collinear phases, it is interesting to ask if thermal fluctuations can generate non-collinear features. 
One particularly interesting observable, often discussed in the context of spin-orbit coupled magnets~\cite{Esaki2025}, is the three-body scalar chirality $\ev{\chi_{ijk}} = \ev{\bm\eta_i \cdot (\bm\eta_j \times \bm\eta_k)}$. 
 We measure this chirality as a function of temperature via its correlator at zero momentum,
\begin{align}
\ev{\chi_\Gamma^2} &\equiv  \frac{1}{N^2}\ev{\sum_{i,j}\chi_i\chi_j}
\end{align}

We find that near the thermal transitions, the FM phase of this model displays a marked chirality $\ev{\chi}$ at finite temperature before the transition to the paramagnet (PM) [Fig.~\ref{fig:full-interchi}(b)].  
At lower temperatures, this behavior occurs near the stripe/FM/FE tricritical point at $J_+ = J_z = 1$.
At higher temperatures, it shifts towards higher values of $J_z$, remaining visible near the stripe/FM boundary at temperatures just below the transition.  
These chiral fluctuations stabilize the ferromagnet, allowing it to encroach past the tricritical point, as visible around $T=0.5$ in Fig.~\ref{fig:full-interchi}(b).

These chiral fluctuations occur even though the original Hamiltonian [Eq.~(\ref{eq:H})] preserves both time-reversal and reflections. 
The resulting ferromagnetic phase, whose order parameter $\eta^z$ transforms under the symmetries in the same ways as the scalar chirality, should therefore exhibit a strong thermal Hall signal as an observable effect. 
As the temperature decreases, the classical collinear order sets in, suppressing the chiral fluctuations. 
Intriguingly, an analogous role for enhancing the scalar chirality can be played by quantum fluctuations in the zero-temperature limit, as discussed in the context of the quantum phase diagram of $H_{\rm pol}$~\cite{veitaskhalifa2026}.

\subsection{Full spin-orbital model: classical treatment}
Next, we study the full Hamiltonian of Eq.~\eqref{eq:qham} on classical spin and orbital degrees of freedom. Because the coupling space of the Hamiltonian of Eq.~\eqref{eq:qham} is so large, we restrict ourselves to couplings computed for twisted bilayer WS$_2$ as we vary two key experimentally tunable parameters, the moir\'e length $a_M$ and the dielectric constant $\varepsilon_r$~\cite{KVMC2026}. In our parameter space, the classical ground states are a ferromagnet (FM), a stripe, an antiferromagnet-ferroelectric (AFM-FE), and an antiferromagnet-antiferroelectric (AFM-AFE).

To sample the full system's larger configuration space, we use Gibbs sampling, alternating between spin updates and orbital updates. The increased configuration space increases thermalization and autocorrelation time of our Markov chain. We improve the efficiency of our simulations by using heatbath updates for the orbital degrees of freedom, in which we directly sample the single-site Gibbs distribution for $\eta$ instead of performing Metropolis accept-reject steps. This is especially important a low temperature, where Metropolis proposals are frequently rejected.  The spins are Heisenberg, so we used cluster updates with the Wolff embedding to update them \cite{wolff_collective_1989}. These cluster updates flip many spins at a time, which allows our Markov walkers to take large steps through configuration space and reduce autocorrelation. 

\begin{figure}
    \centering
    \includegraphics{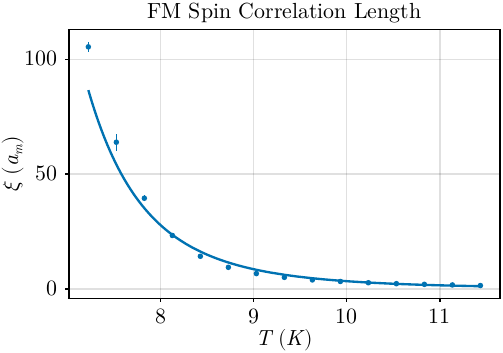}
    \caption{The spin correlation length in the FM phase on $L=240a_m$, fitted S low $T$ Heisenberg $\xi\sim\exp(2\pi\rho_s/T)$. The fitted spin stiffness is $\rho_s = 1.16(23)$ meV. Lower $T$ has been excluded, since values of $\xi>L/2$ are unreliable with periodic boundaries. Typical TMD sample sizes are $L\sim 100a_m$, we expect quasiordering to be observed for $\xi\gtrsim L$.}
    \label{fig:fm-spinxi}
\end{figure}

Due to the continuous $\mathrm{SO}(3)$ spin-rotation symmetry, the Mermin-Wagner theorem prohibits true long-range spin order at finite temperature. The spin-spin correlation length grows exponentially at low $T$, in line with continuum predictions for the  $\mathrm{SO}(3)$ classical nonlinear $\sigma$-model that it should go as $\xi \sim \exp(2\pi \rho_s / T)$ where $\rho_s$ is the spin stiffness, but it displays no true transition at any finite temperature~\cite{ShenkerTobochnik,iwasaki1981correlation,chaikin1995principles} [Fig.~\ref{fig:fm-spinxi}].  Due to the presence of twist-angle disorder, domains with uniform twist angles are often micron-scale in moir\'e TMD flakes. 
For a typical moir\'e superlattice length of $a_M \sim 10$ nm, there would be approximately $10^4$ Wigner molecules in a $\mu m^2$-sized flake, which corresponds to the largest systems we have simulated. 
Our numerical results predict that the spin-correlation length $\xi$ will exceed the mesoscopic system size at low temperatures, leading to an approximately spin-ordered phase. 

The $\eta$ orbital degrees of freedom do undergo an ordering transition, but they are harder to effectively cluster-update in the absence of continuous symmetry \cite{caracciolo_wolff-type_1993}. To reduce critical slowing down near $\eta$ transitions, we therefore also include parallel tempering updates, which exchange system configurations between separate MC simulations running at different $T$ with a Metropolis acceptance probability.

The results of our simulations broadly reproduce the classical ground state diagram found in \cite{KVMC2026}. We find that these ground states undergo transitions to a disordered state at critical temperatures up to about 60K [Fig.~\ref{fig:fulldiagram-order}]. The stripe and AFM/FE phases are especially stable. Regions without clear classical ground states also showed no clear orderings down to the $T$ we swept.

\begin{figure}[t]
    \centering
    \includegraphics{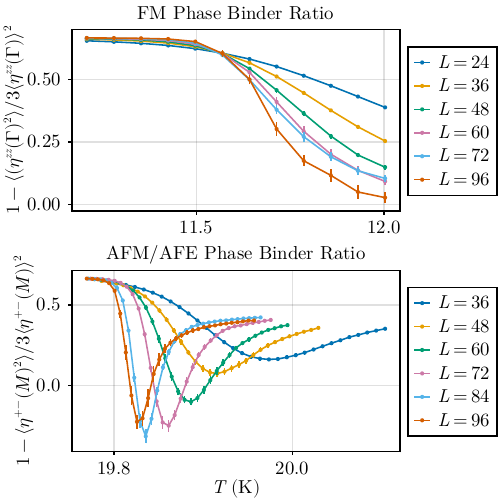}
    \caption{$\eta$ Binder ratios for FM (top) and AFM/AFE (bottom) phases. FM crosses at a single point $T=T_c$ for multiple system sizes, consistent with a 2nd order transition.  AFM/AFE displays a sharpening negative peak as $L$ increases, indicative of a first-order transition~\cite{challa_finite-size_1986}.  Stripe and AFM/FE are qualitatively similar to AFM/AFE. 1st order $T_c$ was determined by extrapolating the location of the peak to infinite system size, following Ref.~\cite{challa_finite-size_1986}}
    \label{fig:classical-binder}
\end{figure}

\begin{table}
    \centering
    \begin{tabular}{|c|c|c|c|}
        \hline
        Phase & $(a_m,\varepsilon_r)$ & Cont.? & $T_c\,(K)$ \\
        \hline
        FM & $(9\text{ nm},5)$ & Y & $11.551(6)$\\
        \hline
        Stripe & $(6\text{ nm},5)$ & N & $34.931(1)$\\
        \hline
        AFM/FE & $(10\text{ nm},11)$ & N & $19.636(2)$\\
        \hline
        AFM/AFE & $(7\text{ nm},11)$ & N & $19.785(5)$\\
        \hline
    \end{tabular}
    \caption{Transition orders and $T_c$ for characteristic points of each phase, determined by Binder cumulants [Fig.~\ref{fig:classical-binder}].}
    \label{tab:critT}
\end{table}

We now turn to the nature of the thermal phase transitions from different ordered phases to the PM.  
For representative points in each phase, we determined the transition temperature, and whether the transition is continuous (second order) or first order, by measuring the Binder cumulant for different system sizes [Fig.~\ref{fig:classical-binder}]. We find that the in-plane phases (stripe, AFM/FE, and AFM/AFE) undergo first-order thermal transitions.
The FM undergoes a continuous Ising transition to the PM (Fig.~\ref{fig:classical-binder}).

Now we consider the transitions between ordered phases in Fig.~\ref{fig:fulldiagram-order}. The FM must have first-order transitions with the other phases, as it breaks time reversal symmetry while the other 3 phases break $C_3$ without breaking time reversal. The only other phase transition is between AFM-AFE and AFM-FE. Sweeping $a_m$ across the transition for constant $\varepsilon_r=10$, we see a bimodal distribution of configuration energies, indicating a first-order transition.

\subsection{Semiclassical monomer-dimer treatment}
\subsubsection{Semiclassicalization}
The purely-classical simulation samples a thermal ensemble of classical configurations. These configurations can be viewed as the subset of the full quantum Hilbert space for which states are permitted no entanglement whatsoever between degrees of freedom on different sites, or between spin $\bm S$ and orbital $\bm \eta$. Of course, order in real quantum systems often cannot be described in these purely classical terms, but a full finite-temperature quantum treatment for frustrated spin-orbital systems is often intractable \cite{troyer_computational_2005}. As a lowest-order semiclassical treatment of entangled degrees of freedom, we now allow the spins to pair up into spin-singlet dimers with $\bm S_i \cdot \bm S_j = -3/4$, so our model, while remaining fundamentally classical, is expressive enough to represent valence-bond orders. Our unpaired spin ``monomers'' still take values on the sphere.

Expanding our state space to include dimers on sites, there is no longer a unique Gibbs measure, as the dimension of the configuration space of monomer spins changes with the number of monomers.  In order to fix the relative statistical weight between dimer and monomer configurations, we must introduce a dimer fugacity $e^{\beta\mu}$ as a free parameter of the simulation. This effectively tunes the  number of quantum states represented by a single monomer. Introducing a dimer fugacity has been done in the study of the dimer-monomer model \cite{heilmann_theory_1972, marcetic_monomer-dimer_2025}.

There is no single natural choice for $e^{\beta\mu}$ which best approximates the behavior of the quantum system. One valid option is to select the fugacity which matches the infinite-temperature state on an isolated cluster of two sites, where 
\begin{equation}
    P(\text{dimer}) = \frac{1}{4} = \frac{1}{1 + e^{-\beta\mu}} \implies \beta\mu = - \log 3 \approx -1.099.
\end{equation}
The interpretation is slightly more subtle in the thermodynamic limit: this condition fixes the conditional probability of two neighboring spins being in a dimer under the assumption that neither of them is already dimerized with a different neighbor. The triangular lattice enhances the number of neighbors with which to dimerize, so at infinite temperature, the monomer fraction at this fugacity is $n_\infty = 0.488$ \cite{federbushMonomerDimerProblemTriangular2011}. At finite temperatures, the quantum thermal state will have a different number of dimers, so the appropriate fugacity to use for an equivalent semiclassicalization is not generally the same, motivating us to retain it as a free parameter.

\begin{figure}
    \centering
    (a) \raisebox{-23ex}{\includegraphics[width=0.4\linewidth]{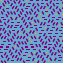}}\quad
    \raisebox{-23ex}{\includegraphics[width=0.4\linewidth]{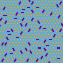}} (b)\\[1ex]
    (c) \raisebox{-23ex}{\includegraphics[width=0.4\linewidth]{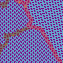}}\quad
    \raisebox{-23ex}{\includegraphics[width=0.4\linewidth]{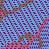}} (d)
    \caption{Snapshots of dimer-monomer configurations: paramagnet ($T=\infty$) at (a) $\beta\mu=+2.63$ and (b) $\beta\mu=-2.63$; (c) valence bond solid (VBS);
    (d) zigzag.
    Purple bonds indicate dimers, orange dots monomers, and highlights indicate rotational (red) and translational (brown) domain walls.}
    \label{fig:dimer-config}
    \subfiglabel{fig:high-pm-config}{a}
    \subfiglabel{fig:low-pm-config}{b}
    \subfiglabel{fig:vbs-config}{c}
    \subfiglabel{fig:zigzag-config}{d}
\end{figure}

We first consider the limiting cases of the semiclassical model in order to get intuition for the fugacity. In the high-temperature limit at fixed $\beta\mu$, the system is in a paramagnetic dimer fluid phase, where the density of dimers is smoothly tuned by $\beta\mu$ (Fig.~\ref{fig:dimer-config}a,b).  At low temperature (large $\beta$), any fixed $\beta\mu$ are dominated in the exponential Boltzmann factor by energetic term $\beta E$, so the system's ground state is independent of fugacity.

When $\beta\mu\to-\infty$ there are no dimers, so the classical behavior is fully recovered. At large $\beta\mu$, almost all sites must be covered by dimers, forming a fluid [Fig.~\ref{fig:dimer-config}(a)] or a solid [Fig.~\ref{fig:dimer-config}(c,d)], depending on whether the space group is broken. For low but nonzero $T$, there must be a transition between these two regimes, at some intermediate $\beta\mu$.

Our model is not the first to represent entangled and unentangled spins by a monomer-dimer graph \cite{dash_vacancy_2026}. However, we do not believe that any previous work has used a monomer-dimer semiclassicalization with a tunable fugacity and a classical vector spin on monomer sites, which allows us to explore magnetic and valence-bond states on an equal footing. This is especially important in the presence of this model's orbital degrees of freedom, which induce effective interactions on top of the underlying dimer-monomer model, thus broadening the set of obtainable phases.

\subsubsection{Semiclassical Monte Carlo}
\begin{figure}[t]
    \centering
    \includegraphics{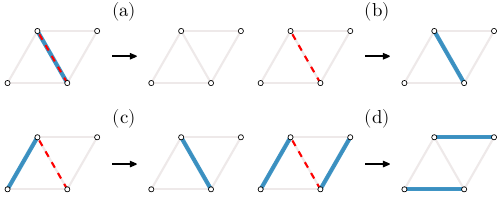}
    \caption{Allowed local dimer (blue bonds) updates given uniformly selected bond (red bond)}
    \label{fig:dimer_schematic}
\end{figure}

Monomer spin and orbital angular momenta can be updated using essentially the same methods as in the fully classical model. For the monomer-dimer configuration, we employ Metropolis-Hastings updates in accordance with the following scheme:
\begin{enumerate}
    \item Choose a pair of neighboring sites uniformly at random.
    \item Depending on the configuration of the two sites, propose a local change to the dimer-monomer graph (see Fig.~\ref{fig:dimer_schematic}):
    \begin{enumerate}
        \item If the sites are part of the same dimer, break the dimer and give the sites uniformly random monomer spins.
        \item If the sites are both monomers, join them in a dimer.
        \item If one site is a monomer and the other a dimer, replace the dimer's current partner with the monomer, and give the old partner a random monomer spin.
        \item If both sites are part of distinct dimers, which are adjacent to each other in a rhombic plaquette, swap their partners.
        \item Otherwise, no reversible local move is possible, so do nothing
    \end{enumerate}
    \item Accept change with standard Metropolis acceptance probability $\min(e^{-\beta\Delta H+\beta\mu\Delta N_d}, 1)$, where $N_d$ the number of dimers in the system
\end{enumerate}

Ergodicity is satisfied because for any dimer configuration, the algorithm can first break all dimers in the configuration, and then reach an arbitrary new dimer configuration by forming dimers along the necessary bonds. Such an update path would have non-zero probability as they comprise moves of the cases (a,b) above, with non-zero acceptance probabilities. Detailed balance is satisfied since steps (a,b,d) can be undone by selecting the same bond in the next update step, while (c) can be undone by selecting the old dimer bond. The Metropolis probability then correctly weights the probability flow to satisfy detailed balance, accounting for the dimer fugacity in steps where dimers are broken/formed.

A variant of this scheme is to propose random $\eta$ updates at the same time as the dimer proposals, accepting them jointly based on the total energy change. This reduces efficiency because of rejected proposals, but it is important for reducing glassiness near melting transitions, where alternating updates prevent effective exploration of configuration space. 

Using Monte Carlo to directly detect deeply first-order phase transitions between ordered monomer and dimer phases is difficult because both states are metastable for a broad parameter range around the transition. Markov Chain Monte Carlo must eventually converge on a fixed point distribution which minimizes the free energy at any particular temperature, but metastability makes it difficult to nucleate competing phases efficiently. Instead of allowing MCMC to walk towards the free energy minimizer, we instead use thermodynamic integration (TI), as discussed in \cite{landau_guide_2021} (ch.~5.8) to calculate the free energy of each phase explictly. It is difficult to calculate the entropy of a particular phase just from MC time series information. We are, however, able to calculate the difference in entropy between two different points in the same phase by integrating the differential form
\begin{equation}
    dS = \beta U dT + N_d d(\beta\mu),
\end{equation}
along a contour in parameter space, where $U$ is the total energy and $N_d$ is the total number of dimers. Crucially, the entropy  of each phase is known analytically in various limits of our model: the nonotrivial limits are that the infinite-temperature configuration entropy of close-packed (that is, $\beta\mu \to \infty$) dimers on a triangular lattice is known to be 0.42859 \cite{fendley2002classical} and that the zero-temperature classical entropy of orbital $\eta$ is given by the equipartition theorem. These facts allow us to compute the free energy at any arbitrary point within a phase by quadrature and locate phase transitions where the free energies of different branches cross.

The derivatives $\beta U, N_d$ of entropy for each phase are found by running Monte Carlo simulations initialized in the desired phase along the integration path, using mostly alternating $\eta$ heatbath with $S$ dimer Metropolis. The VBS melting transitions are determined using joint $\eta$-$S$ Metropolis, as described above, to avoid glassy behavior that would otherwise freeze the liquid in place without crystalline order.

\subsubsection{Results}

To obtain $\beta\mu$--$T$ phase diagrams of these transitions, we conducted sweeps at representative points of each classical phase. At the AFM-AFE and FE points, we find a $\beta\mu$-driven transition between the classical AFM-AFE/FE phase and a dimer solid, either a VBS or a zigzag [Fig.~\ref{fig:dimer-config}(c) and (d), resp.]. For both points, we find that their respective dimer phases expand to lower $\beta\mu$ as $T$ decreases, reflecting that the dimer phases are energetically lower than the classical phases (Fig.~\ref{fig:dimer-config}). This is in line with the semiclassical optimization in the appendix of \cite{KVMC2026}, which found the VBS dimer phase to have lower energy than the classical phases at these points.

At the FM and stripe points, we find a similar situation, just with reversed preferences: there are still three phases, a magnetically ordered state, a dimer solid, and a disordered paramagnet/dimer liquid, but the magnetic phase is the ground state and the solid melting temperature is higher than the magnet's transition temperature.  The transition line has nonzero slope on a $\beta \mu$-$T$ plot when the monomers are compressible, that is, their density varies substantially with fugacity.

\begin{figure}[t]
    \centering
    \includegraphics{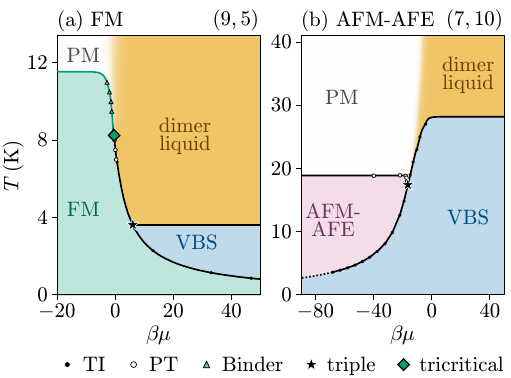}
    \caption{$\beta\mu$--$T$ phase diagram in (a) classical FM and (b) classical AFM-AFE / quantum VBS phase. The parameters in the upper right are $(a_M, \varepsilon_r)$, with $a_M$ given in nanometers. The continuous FM/PM phase boundary is found by locating Binder ratio crossings between $L=24$ and $L=48$ (Binder). First-order transitions are found by both parallel tempering (PT), which is effective when Monte Carlo is able to nucleate one phase in a bath of the other,  and thermodynamic integration (TI), which calculates the entropy and free energy for each branch by integrating from known references.  The FM continuous transition becomes first-order at a tricritical point, and the melting transitions meet the dimer-monomer transitions at triple points.  The color of the disordered state interpolates between all-monomers in the PM and all-dimers in the liquid in a perceptually uniform way.}
    \label{fig:vbs-phases}
\end{figure}

\section{Conclusion and Outlook}
In our work, we considered the thermal phase diagram of a spin-orbital Hamiltonian that describes interacting $\nu = 3$ Wigner molecules on a triangular lattice. 
Our results are directly relevant to twisted TMD platforms~\cite{CrommieWang2024,Liu_2026}, where lattices of Wigner molecules have been observed via imaging their charge density, but the nature and temperatures of their spin-orbital orders remain unknown. 
Along the way, we have introduced a novel semiclassical Monte Carlo technique that can capture the competition between local on-site ordering of spins and dimer-like VBS phases, while coupling to additional orbital degrees of freedom. 

Looking forward, a natural direction for future research would be to benchmark the accuracy of our algorithm in capturing a transition from an unentangled monomer state to an entangled valence bond state.
This would enable us to access a broader class of thermal phases in models that intertwine spin and orbital degrees of freedom, such as the Kugel-Khomskii Hamiltonian~\cite{kugel1982jahn,koch2026kugel}.
It is also interesting to ask if the dimer fugacity $\beta \mu$ can be quantitatively determined via matching with low-temperature behavior derived from quantum mechanics.
Another future direction is to also represent spin triplet states by assigning dimers with a classical spin polarization. Such an approach would remove our current method's bias towards antiferromagnetic orders.
Finally, recent studies argue that Mott-insulating states at higher integer fillings in twisted TMDs may exhibit significant charge fluctuations~\cite{KC2026,zhang2026correlated}, which can modify our Hamiltonian by introducing significant farther neighbor interactions and ring exchanges. 
We leave these intriguing questions to future work. 

\section{Acknowlegements}
The computations in this work were performed using SDSC Expanse cluster through allocation PHY260413 from the Advanced Cyberinfrastructure Coordination Ecosystem: Services \& Support (ACCESS) program~\cite{access}, which is supported by U.S. National Science Foundation grants No. 2138259, No. 2138286, No. 2138307, No. 2137603, and No. 2138296.

\bibliography{classical_wigner}

\end{document}